\documentclass[
reprint,
groupedaddress,
showpacs,
showkeys,
amsmath, amssymb,
aps,
prl,
]{revtex4-2}

\usepackage{upgreek}
\usepackage{xcolor}
\usepackage{graphicx}% Include figure files
\usepackage{dcolumn}% Align table columns on decimal point
\usepackage{bm}% bold math
\usepackage[colorlinks=true, allcolors=blue]{hyperref}% add hypertext capabilities
\usepackage{comment}
\usepackage[normalem]{ulem}
\graphicspath{{figures/}}
\usepackage[separate-uncertainty=false]{siunitx}
\usepackage{braket}
\usepackage{xspace}
\usepackage{xstring}

\newcommand{\suppress}[1]{\textcolor{brown}{}}

\newcommand*{\aref}[1]{%
	\IfBeginWith{#1}{eq:}{Eq.~\eqref{#1}}{}%r
	\IfBeginWith{#1}{fig:}{Fig.~\ref{#1}}{}%
	\IfBeginWith{#1}{tab:}{Table~\ref{#1}}{}%
	\IfBeginWith{#1}{appendix:}{Appendix~\ref{#1}}{}%
	\IfBeginWith{#1}{sec:}{Section~\ref{#1}}{}%
	}

\usepackage{tikz}
	
\DeclareSIUnit\gauss{G}

\begin{document}

\title{Domain Formation across a Para-Ferromagnetic Quantum Phase Transition }

\author{Giacomo Guarda$^{1,2}$}
\thanks{These two authors contributed equally to this work.}
\author{Elena Poli$^1$}
\thanks{These two authors contributed equally to this work.}
\author{Diego Andreoni$^{1,2}$}
\author{Killian Guerrero$^{1,2}$}
\email{kg.guerrerofeuillet@unitn.it}
\author{Franco Dalfovo$^1$}
\author{Alessio Recati$^{1,2}$}
\author{Gabriele Ferrari$^{1,2}$}
\author{Alessandro Zenesini$^{1,2}$}
\author{Giacomo Lamporesi$^{1,2}$}

\affiliation{$^1$Pitaevskii BEC Center, CNR-INO and Dipartimento di Fisica, Universit\`a di Trento, 38123 Trento, Italy}

\affiliation{$^2$Trento Institute for Fundamental Physics and Applications, INFN, 38123 Trento, Italy}

\begin{abstract}
As a system dynamically passes through the critical point of a second-order phase transition, spatial domains characterized by different values of the order parameter may form. 
Here, we experimentally investigate the para- to ferromagnetic quantum phase transition in an elongated flat atomic superfluid spin mixture driven by an interconversion term. 
We perform linear ramps on the coupling strength across the critical point with different speeds and measure the resulting domain wall density. 
Our experiment provides a comprehensive description of domain formation covering both slow quenches, where the Kibble--Zurek scaling applies, and fast quenches, where dynamical instabilities dominate, leading to saturation of the domain density. 
The agreement with Gross-Pitaevskii simulations supports the observations and confirms that coherently coupled atomic mixtures are powerful platforms for the study of non-equilibrium phenomena and phase transitions.  
\end{abstract}

\maketitle

%%%%%%%%%%%%%%%%%%%%%%%%%%%%%
%\paragraph{Introduction ---}
Driving a system across the critical point of a second-order phase transition leads to the spontaneous formation of spatial domains of the order parameter \cite{delCampo2014}. 
This occurs in many systems, from condensed-matter — including crystalline solids \cite{Amelinckx1972}, liquid crystals \cite{Chuang1991}, magnetic materials \cite{Schafer2020}, superfluid helium \cite{Baeuerle1996, Ruutu1996}, and superconductors \cite{Carmi2000,Monaco2006} — to ultracold atomic gases \cite{Weiler2008, Lamporesi2013, Corman2014, Navon2015, Lee2024} and cosmologically \cite{Kibble1976, Kibble1980}. The highly non-trivial dynamics of domain formation depends on the type of phase transition and 
the rate at which the critical region is crossed. 
In second-order phase transitions the relaxation time diverges, preventing the establishment of long-range order on arbitrarily short timescales; 
as a result, causally disconnected regions evolve independently, and locally select the broken-symmetry state, imprinting a characteristic length onto the post-transition configuration. 
For slow crossings, such that the order parameter grows during the quench, the Kibble–Zurek (KZ) mechanism \cite{Kibble1976,Zurek1985} provides a unified framework and predicts universal power-law scaling for the average domain size as a function of the quench rate; the scaling is characterized by both static and dynamic critical exponents of the system universality class. Instead, for very fast quenches, the system is suddenly driven into a strongly out-of-equilibrium state, and the characteristic domain size is the result of post-quench dynamics and coarsening.

In recent years, several platforms have become available, allowing for the realization of specific-model Hamiltonians with precise control over state preparation and evolution. 
With ultracold atoms, domain formation  has been investigated theoretically \cite{Zurek2009, Damski2010, delCampo2011} and experimentally \cite{Weiler2008, Lamporesi2013, Corman2014, Navon2015, Lee2024} in the transition from normal to superfluid gas  across the critical temperature, where the critical behavior is governed by thermal fluctuations. 
Dynamical properties and scaling laws have also been explored in quantum phase transitions (QPTs) as, for instance, in the Mott insulator-to-superfluid $U(1)$ QPT in optical lattices \cite{Chen2011}, and across the paramagnetic (PM) – ferromagnetic (FM) $\mathbb{Z}_2$ QPT in superfluid spin mixtures \cite{Nicklas2015, De2014} and spinor condensates \cite{Huh2024}.
The KZ mechanism \cite{Keesling2019} and the coarsening after a sudden quench \cite{Manovitz2025} were recently reported for antiFM QPTs in Rydberg atom chains. However, the interplay between the KZ regime and the dynamical instabilities across the phase transition is still to be experimentally investigated. 

In this Letter, we study the domain formation in a quasi-one-dimensional pseudo-spin mixture \cite{Cominotti2023} driven across a PM--FM QPT. 
By crossing the critical point at different speeds, we measure the density of domain walls (DWs), which separate adjacent magnetic domains with opposite magnetization. We compare our observations with one-dimensional Gross-Pitaevskii (GP) simulations at zero temperature to assess the emergence of universal scaling behavior in the KZ regime and its breakdown for rapid quenches. Our results provide insight into the interplay between critical dynamics and dynamical instabilities in the formation of magnetic domains.

%%%%%%%%%%%%%%%%%%%%%%%%%%%%%%%%
%\paragraph{Experimental platform ---}
We use a Bose-Einstein condensate (BEC) of sodium atoms confined in a quasi-one-dimensional flat potential of length $L\sim300\ \mu$m. Atoms can populate two hyperfine states, $\ket{F, m_F}=\ket{1,-1}=\ket{\downarrow}$ and $\ket{2,-2}= \ket{\uparrow}$, with densities $n_{\downarrow}$ and $n_{\uparrow}$, and total density $n=n_{\uparrow}+n_{\downarrow}$. The intra- and inter-component scattering lengths are $a_{\downarrow\downarrow}=54.5\,a_0$ and $a_{\uparrow\uparrow}= a_{\uparrow\downarrow}=64.3\,a_0$, where $a_0$ is the Bohr radius, resulting in an immiscible mixture.
In the presence of a coherent coupling of amplitude $\Omega$ between the two spin states, phase separation is inhibited and the system, described by a spinorial order parameter, can be driven across a QPT \cite{Recati2022,Cominotti2023}, from a quantum Ising-like PM to an easy-axis FM, by tuning the ratio between coupling and interactions.

\begin{figure}[t!]
    \centering
    \includegraphics[width = \columnwidth]{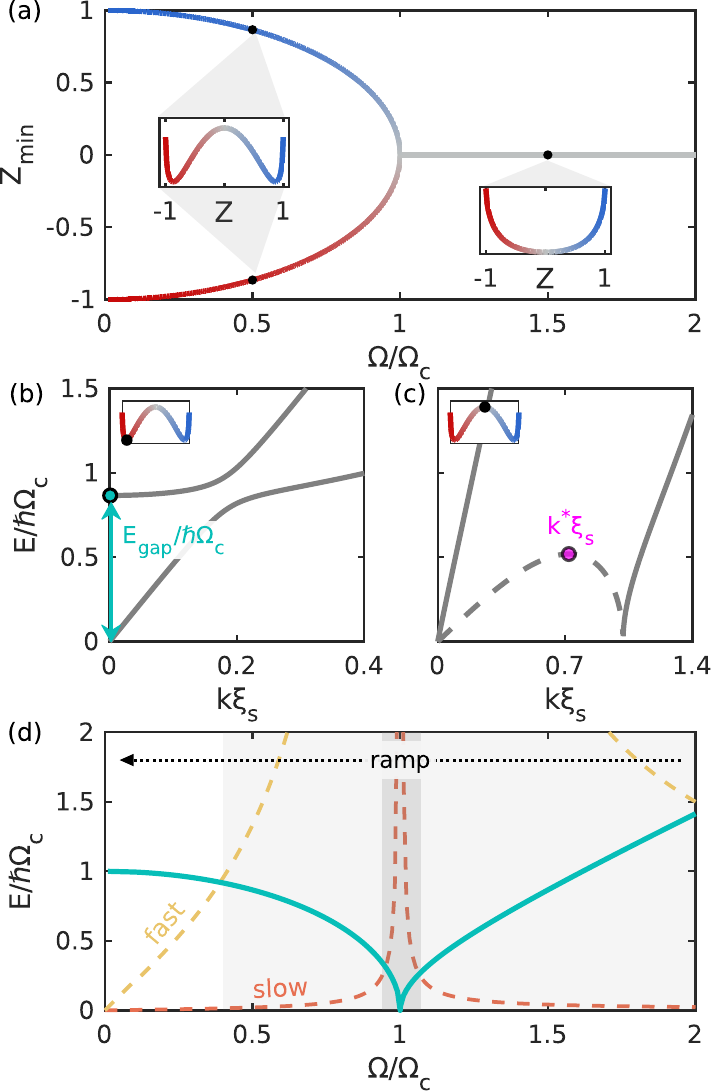}
    \caption{Theoretical description of the PM–FM QPT.
(a) Magnetization in the energy minima as a function of $\Omega/\Omega_c$. 
Insets show the energy landscape as a function of $Z$.
(b) Excitation spectrum calculated in a minimum of the energy landscape (black dot in inset) in the FM region for $\Omega=0.5\,\Omega_c$, highlighting the gapless phononic density mode and the gapped spin mode. The characteristic magnetic length scale $\xi_s=\sqrt{\hbar/2m\Omega_c}$ is used as length unit.
(c) Energy spectrum for $Z=0$, corresponding to the energy maximum (black dot in inset); the dashed line corresponds to the imaginary part of the phononic mode energy, in the range of $k$ where the system is dynamically unstable; $k^*$ is the wave vector of the most unstable mode.
(d) Spin excitation gap $E_\text{gap}$ (solid cyan), showing gap closure at the critical point. Dashed lines show $E_\text{d}$ for two ramp speeds, a slow and a fast one. The grey areas correspond to the frozen regimes for each ramp. Here, $\Omega_c/(2\pi) = 1$ kHz, $\tau_q=0.5$\,ms and 32 ms for the fast and slow ramps.}
    \label{fig:fig1}
\end{figure}

The properties of homogeneous and stationary states are captured by the mean-field energy density functional \cite{Abad2013, Recati2022}
\begin{equation}
    \varepsilon_{\mathrm{MF}} = \frac{n}{2}\biggl( \frac{\kappa n }{2}Z^2 -\hbar\Omega \sqrt{1-Z^2} - \hbar\delta_\mathrm{eff}Z\biggr),
    \label{eq:MFenergy}
\end{equation}
where $\kappa = [(g_{\uparrow\uparrow} + g_{\downarrow\downarrow}) -2g_{\uparrow\downarrow}]/2$ is the relevant spin coupling constant with $g_{\sigma \sigma'}=4\pi \hbar^2 a_{\sigma \sigma'}/m$,
$Z=(n_{\uparrow}-n_{\downarrow})/n$ is the magnetization, 
and $\hbar\delta_\mathrm{eff}= \hbar\delta - n\Delta$ is an effective $\mathbb{Z}_2$ symmetry-breaking term incorporating both the detuning $\delta$ between the microwave radiation and the hyperfine transition, and the asymmetry of the intracomponent interactions,  $\Delta = (g_{\uparrow\uparrow} - g_{\downarrow\downarrow})/2$.
For $\delta_\mathrm{eff} = 0$, Eq.~\eqref{eq:MFenergy} exhibits $\mathbb{Z}_2$ symmetry, and $Z$ serves as the effective order parameter of the PM--FM QPT. Changing the coupling $\Omega$, 
we can cross the critical point $\Omega_c = |\kappa| n/\hbar$. 
For $\Omega > \Omega_c$, the system is PM, characterized by each atom being in a superposition of the two spin states, and a single-minimum energy landscape as a function of $Z$. 
For $\Omega < \Omega_c$, the symmetry is spontaneously broken, the system is in a FM phase, and the energy landscape shows a double-well structure [\aref{fig:fig1}(a)], with the minima at two nonzero values of $Z$ with opposite signs and a maximum at $Z=0$.

\begin{figure*}[t!]
    \centering
\includegraphics[width = 1\textwidth]{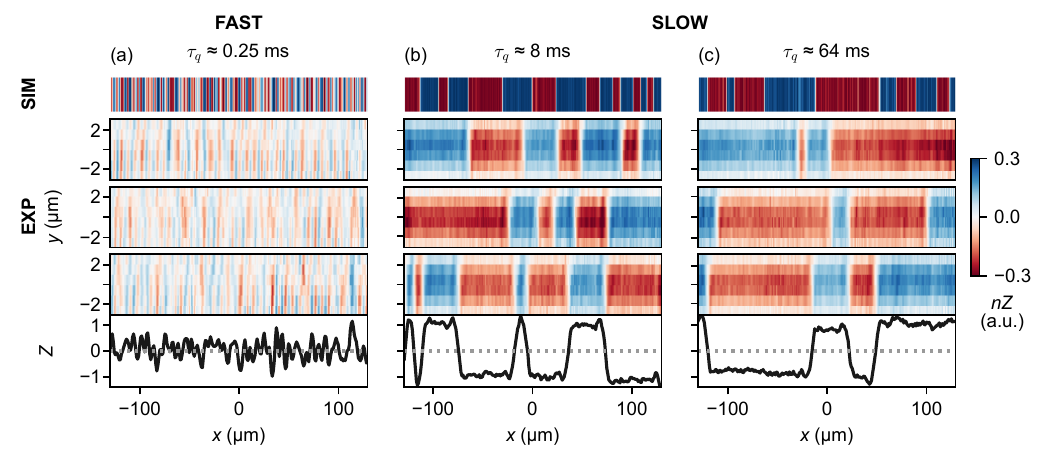}
    \caption{Snapshots of magnetization patterns for three ramps across the transition, with $\tau_q = 0.25, 8$ and $64$ ms. Blue and red domains refer to $\ket{\uparrow}$ and $\ket{\downarrow}$ regions, respectively. Top panels correspond to 1D numerical simulations (1D profiles are extended in the transverse direction for visibility purposes only). The other three panels in each column are examples of experimental data. For the lowest panel, we also report the magnetization profile $Z(x)$ upon integrating along the transverse direction. The figure highlights that the density of DWs decreases with slower quenches.  }
    \label{fig:fig2}
\end{figure*}

%%%%%%%%%%%%%%%%%%%%%%%%%%%%%%%%%
%\paragraph{Relevant energies and timescales.}
We prepare a BEC in $\ket{\downarrow}$ and adiabatically bring it to the ground state in the PM phase, at $Z\sim0$, in the presence of a coupling with amplitude $\Omega=2\pi\times 1.6\,\text{kHz}$,  which corresponds to $\simeq 2\Omega_c$ for our gas parameters. Then we drive the system from the PM to the FM regime, crossing $\Omega_c$ with a linear ramp of the control parameter, 
$\Omega(t)=\Omega_c(1-t/\tau_q)$, 
in the interval 
$t \in [-\tau_q,\tau_q]$, 
from $2\Omega_c$ to $0$.

The relevant timescales of the system's response to the quench are related to its excitation spectrum. A coherently coupled mixture has two excitation branches, commonly referred to as the density and spin channels. The first is the gapless Goldstone mode of a superfluid, due to breaking of the $U(1)$ symmetry associated with the conservation of the total atom number; the second is the FM magnon, which, in the $k\to 0$ limit, has an energy gap $E_\text{gap}$ [see \aref{fig:fig1}(b)].
In a $\mathbb{Z}_2$ symmetric system, $E_\text{gap}$ vanishes at the transition and the response time $\tau_r=h/E_\text{gap}$ of the system diverges [\aref{fig:fig1}(d)], together with the correlation length of the fluctuations of the magnetic order parameter. A ramp in $\Omega$ introduces a driving energy $E_\text{d} = h |\dot{E}_\text{gap}|/E_\text{gap}$, corresponding to a driving timescale $\tau_d = h / E_\text{d}$. When $E_\text{gap} \gg E_\text{d}$ ($\tau_r \ll \tau_d$), the system is able to follow the driving (\textit{adiabatic regime}), whereas for $E_\text{gap} \ll E_\text{d}$ ($\tau_r \gg \tau_d$) the response of the system is slower than the driving (\textit{frozen regime}) \cite{Lee2009}.
In the presence of a small residual symmetry-breaking $\delta_\mathrm{eff} \neq 0$ term, $E_\text{gap}$ no longer vanishes at the transition, and the critical point is replaced by a smooth crossover. Nevertheless, the qualitative behavior is preserved, provided that the driving is strong enough to enter the \textit{frozen regime}, with $E_\text{d} \gg E_\text{gap}$ over part of the ramp. 

For slow ramps, the system starts in the adiabatic regime on the PM side, enters the frozen regime approaching the critical point, and eventually re-enters the adiabatic regime on the FM side. According to the KZ mechanism, the correlation length at the exit of the frozen region sets the characteristic length of the formed domains.
For fast ramps, instead, the system is already in the frozen regime well before reaching the critical point, and it has $Z \simeq 0$ at the end of the ramp. But, on the FM side, $Z=0$ corresponds to a maximum in the spin energy landscape and hence domain formation is primarily triggered by the unstable modes ($k \simeq k^*$) of the spin excitation spectrum  [\aref{fig:fig1}(c)].

\begin{figure*}[t!]
    \centering  \includegraphics[width = \textwidth ]{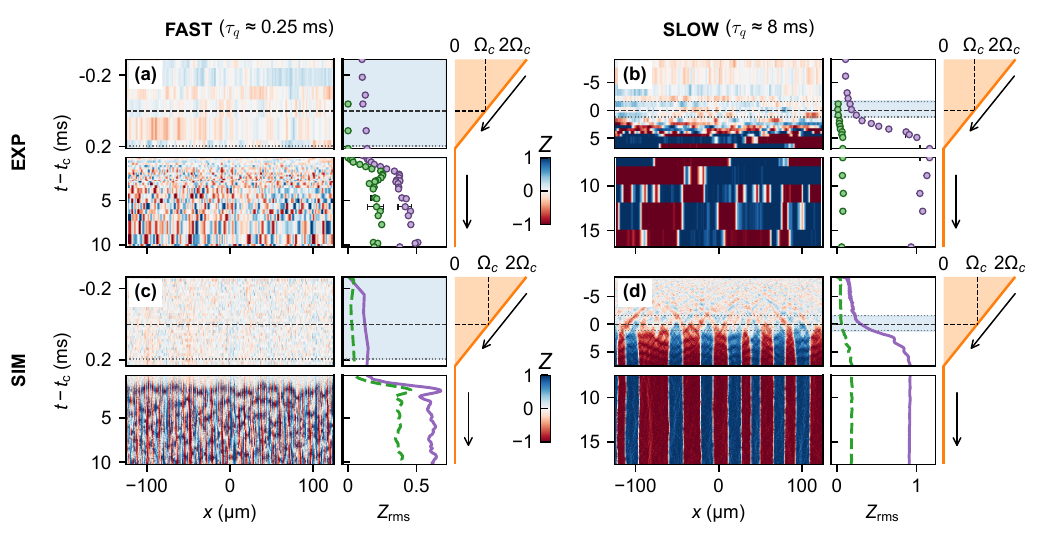}    \caption{Magnetization dynamics. A fast (a,c) and slow (b,d) ramp cases have been investigated both with direct experimental measurements (a-b) and numerical simulations (c-d). 
    In each case, the magnetization profiles are shown during (top panel) and after (bottom panel) the ramp on $\Omega$. $Z_\mathrm{rms}$ is plotted (purple) in the right panels as a function of time. In the same panels, we also show the contribution of the dynamical instability mode to the magnetization (green). The dashed horizontal lines indicate the critical point of the QPT and the shaded region around it corresponds to the frozen regime. Error bars in the right panels in (a) and (b) are statistical averages over around 10 repetitions.}
    \label{fig:fig3}
\end{figure*}

%%%%%%%%%%%%%%%%%%%%%%%%%%%%%%
%\paragraph{Magnetization growth dynamics ---}
Our observable is the local magnetization $Z$, which is  extracted by imaging the atoms in-situ with a phase contrast imaging (PCI), allowing for an appropriate spatial resolution of the spin structure. 
This PCI yields a 2D signal proportional to the magnetization integrated along the imaging direction; by further integrating it in the other transverse direction, we obtain the 1D magnetization profile $Z(x)$. 
Typical examples are reported in \aref{fig:fig2} for different $\tau_q$, clearly showing that slower ramps lead to larger spin domains.
Fig.~\ref{fig:fig3} shows the typical evolution of $Z(x)$ during and after the ramps, from both experimental measurements (a,b) and GP simulations (c,d). 
Two significant distinct cases are reported, which we refer to as \textit{fast} and \textit{slow} ramps.  
For the experimental images, the profile of $Z(x)$ at each time $t$ corresponds to a different realization, while numerical simulations follow the evolution of the same system for a given initial noise. 
For a direct comparison, we also compute the root mean square $Z_\mathrm{rms}=(\overline{Z^2}-\overline{Z}^2)^{1/2}$, where 
%$\overline{Z}=\frac{1}{L}\int_{-L/2}^{L/2} Z(x)dx$ is 
the bar stands for spatial average (purple points and lines in \aref{fig:fig3}).
In all cases $Z_\mathrm{rms}$, averaged over several realizations, starts to increase after the critical point is crossed. In the fast case, it saturates long after the end of the ramp, whereas in the slow case, it saturates during the ramp. 
Green points and dashed lines in the same panels show the contribution associated with the dynamical instability of magnons, extracted by integrating the peak around $k^*$ in the spatial power spectrum of $Z(x,t)$. Consistently with the picture described in \aref{fig:fig1}, $k^*$ plays a dominant role for fast ramps, where the system experiences an almost instantaneous quench to $\Omega=0$, but its role is negligible for slow ramps.\\

\begin{figure}[b!]
    \centering
    \includegraphics[width = \columnwidth]{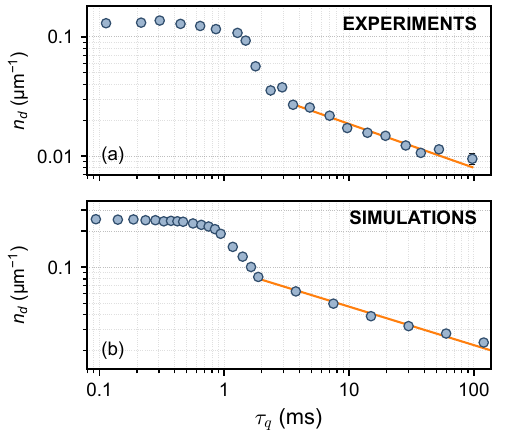}
    \caption{Experimental (a) and numerical (b) results for the density of domain walls as a function of $\tau_q$. Each point is obtained by averaging over about 100 realizations. Standard deviations on the mean for all points are of the order of, or smaller than the marker size.
   }
    \label{fig:fig4}
\end{figure}

%%%%%%%%%%%%%%%%%%%%%%%%%%%%%%%%%%
%\paragraph{Domain size and scaling ---} 
Figure~\ref{fig:fig4} shows the DW density $n_d$ measured in experiments (a) and simulations (b) as a function of the quench time $\tau_q$. The DWs in the experiment are counted after a waiting time $t_w=10$~ms from the end of each ramp, to keep atom losses negligible while ensuring
that the system has reached a steady magnetization pattern. DWs are identified as peaks in the spatial derivative $dZ(x)/dx$. To distinguish DW signals from imaging noise and small-amplitude magnetization fluctuations, we only count peaks whose amplitude exceeds a given threshold. 
Qualitatively, experiments and simulations give the same behavior $n_d$ {\it vs.} $\tau_q$, also consistent with previous theoretical studies of dynamical crossing QPTs~\cite{Sabbatini2012,Chesler2015,Kou2023,Zeng2023}. On a more quantitative side, we find that, for slow ramps ($\tau_q \gtrsim 2$ ms), $n_d$ scales as $\tau_q^{-\alpha}$, in agreement with the KZ mechanism. 
A fit to the experimental data provides $\alpha=0.37(3)$, while from the simulations we obtain $\alpha=0.34(2)$.
We notice that for a mean-field description of a $\mathbb{Z}_2$ QPT $\nu=1/2$ and  $z=1$, therefore $\alpha=\nu/(1+z\nu)=1/3$. 
For fast ramps ($\tau_q \lesssim 1$ ms), $n_d$ becomes almost independent of $\tau_q$. 
The domains initially form with a characteristic length scale given by $1/k^*$, and then undergo a coarsening process. Simulations show that the main mechanism consists of two domains of the same sign merging into a larger one. Eventually, the number of domains reaches a steady value, which can be explained with a simple energy balance argument.
After quench, the system possesses an excess energy $E_\text{exc}$, with respect to the ground state, as it is initially in the $Z=0$ configuration,  at a maximum of the energy functional. Then, at the end of the coarsening, the final number of DWs, $N_f$, will be the one that fulfills energy conservation. Since each DW is expected to have an associated  energy cost $\sigma$, one deduces that $N_f=E_\text{exc}/\sigma$. Such a condition has been indeed verified in the numerical analysis. 
The existence of two regimes and of a characteristic quench time separating them has been theoretically discussed in 
Refs. \cite{Sabbatini2012,Kou2023,Chesler2015}. We find both experimentally and theoretically that such characteristic $\tau_q$ is of the order of $\tau_r$ at the end of the ramp ($\simeq 2\pi/\Omega_c$) in agreement with the prediction in Ref.~\cite{Kou2023}.
Notice that the saturation mechanism of $n_d$ for fast quenches differs from the ones discussed in \cite{Donadello2016,Ko2019,Goo2021,Goo2022} for thermal phase transitions, and also from the one in the theory of Ref.\cite{Kou2023} due to a different quench protocol. \\

In conclusion, we investigated the spin dynamics in a coherently coupled superfluid mixture driven across a quantum phase transition from a para- to a ferromagnetic state.
We obtained a full picture of the domain formation mechanism by monitoring the spin dynamics and density of magnetic domain walls formed across the transition over a wide range of driving speeds.
For slow quenches, the number of domains scales as a power law with quench rate, in agreement with KZ mechanism, while for fast ones, KZ mechanism breaks down, the strongly out-of-equilibrium system, triggered by dynamical instabilities, undergoes a coarsening mechanism, with a final number of domains mainly determined by energy balance constraints. 
We find that the crossover between the two regimes can be understood in terms of a competition between the response timescale of the critical dynamics, and the timing from the crossing of the critical point to the end of the driving.

Our results confirm the robustness of coherently coupled superfluid mixtures as a powerful tool for the study of nonlinear phenomena, QPTs and quantum simulation of field theories~\cite{Farolfi2021QT,Cominotti2023,Zenesini2024,Zhang2026,Zhang2026b}. 
In particular, ferromagnetic superfluids share strong analogies with lattice spin systems belonging to the quantum Ising model universality class, and therefore represent a complementary and versatile platform for studying ferromagnetism. 
We expect that this work will naturally trigger further investigation in strict 1D and 2D geometries and the study of finite temperature effects.\\

%%%%%%%%%%%%%%%%%%%%%%%%%%%%%%%%%%

\begin{acknowledgments}

%%%%%%%%%%%%%%%%%%%%%%%%%%%%%%%%%%
\paragraph{Acknowledgments ---}
We acknowledge funding from Provincia Autonoma di Trento and from INFN through the RELAQS project. 
The European Union’s Horizon research and innovation programme supported this research through the QFIELBS project  (ERC-2024-ADG, Grant Agreement No. 101199451) and through the STAQS project (QuantERA II, Grant Agreement No. 101017733).
{\textit{Views and opinions expressed are, however, those of the authors only and do not necessarily reflect those of the European Union; Neither the European Union nor the granting authority can be held responsible for them. }}
This work was supported by Q@TN, the joint lab between the University of Trento, FBK - Fondazione Bruno Kessler, INFN - National Institute for Nuclear Physics, and CNR - National Research Council.\\
\end{acknowledgments}

\paragraph{Note about the use of AI ---}
ChatGPT was used to assist in writing the code for experimental data analysis and figure generation. \\

%\paragraph{Data availability ---} The data that support the findings of this article are publicly available \cite{}

%\bibliography{bibliography.bib}


\vspace{1.5em}

\onecolumngrid
\begin{center}
  \textbf{\large End Matter}
\end{center}
\twocolumngrid

\paragraph{Box trapping potential and flattening ---}
Sodium atoms are initially confined by two red-detuned beams at $1064$~nm: a main elongated optical dipole trap which provides a strong transverse trapping frequency $\omega_r/2\pi=\SI{2}{\kilo\hertz}$ and a weak axial confinement along $x$, and a secondary orthogonal optical dipole trap which limits the axial center-of-mass motion to below $5\,\mu$m. A blue-detuned beam at $532$~nm, shaped by a digital micromirror device (DMD) and propagating along the transverse direction, generates a repulsive optical potential that compensates for the axial harmonic confinement and defines a box of length $L\simeq300\,\mu$m. The DMD patterns are imaged on the atomic plane with an optical resolution of $1\,\mu$m. Three pixels on the DMD correspond to the resolution limit on the atoms, allowing us to locally tune the intensity with about ten levels. The procedure to obtain the DMD pattern compensating the harmonic confinement is described below.

The inhomogeneous part of the potential $\delta V(x)=V(x)-\overline{V}$ induces spatial density variations $\delta n(x)=n(x)-\overline{n}\propto-\delta V(x)$ which, through the density-dependent effective detuning $\hbar\delta_\mathrm{eff}(x)=\hbar\delta-n(x)\Delta$, translate into spatial variations of the ensemble-averaged magnetization $\langle Z (x)\rangle \propto-\delta n(x)$ upon crossing the PM--FM QPT near $\delta_\mathrm{eff}=0$.
Measuring $\langle Z(x)\rangle$ thus allows us to probe the inhomogeneous part of the potential $\delta V(x)$ and compensate for it by adjusting the DMD pattern accordingly.
While using direct measurements of $\delta n(x)$ would also provide us access to $\delta V(x)$, the advantage of this approach is that the measured signal vanishes locally for a flat potential profile, making it robust against imaging imperfections.
In practice, we determine the appropriate DMD pattern through an iterative feedback procedure.
Starting from an inverted parabolic DMD pattern with soft walls, we tune the magnetic field to obtain a vanishing spatial and ensemble average of the magnetization, $\overline{\langle Z(x)\rangle}\simeq 0$, which is a good proxy to $\overline{\delta_\mathrm{eff}}\simeq0$ due to $\mathbb{Z}_2$ symmetry, and iteratively update the pattern according to
\begin{equation}
    \mathrm{DMD}_{i+1}(x)=\mathrm{DMD}_{i}(x)+K_\mathrm{p}\langle Z(x)\rangle_{i},
    \label{eq:feedback_mag}
\end{equation}
where $i$ indexes the feedback steps and $K_\mathrm{p}<0$ is the feedback gain.
At each step, $\langle Z(x)\rangle_s$ is computed from phase contrast images of eight realizations of the same quench protocol, ramping the coupling from $\Omega/2\pi=1.6$ kHz to zero in 8 ms.
$\mathrm{DMD}_{i}(x)$ typically converges in $\sim10$ steps.\\

\paragraph{Initial state preparation ---} The BEC is prepared in the $\ket{\downarrow}$ state. To initialize the system for the quench protocol, we follow the procedure described in \cite{Cominotti2023}. The coupling between the spin states is realized using microwave radiation. Starting from a large detuning, $\delta\gg\Omega$, we ramp up the microwave power to achieve a coupling strength of $\Omega=2\pi \times 1.6\,\text{kHz}$, corresponding to approximately $2\Omega_c$ for our gas parameters. We then slowly reduce the detuning to adiabatically rotate the atomic state and prepare the system in the paramagnetic phase at $\delta_\mathrm{eff}=0$.\\

\paragraph{Calibration of $\Omega_c$ ---}
To calibrate the critical coupling $\Omega_c$, we follow the approach introduced in \cite{Farolfi2021QT}.
The measurement starts with the system fully polarized in state $\ket{\downarrow}$. The microwave coupling is suddenly turned on at $\Omega$ and the system is allowed to evolve for a variable time  to characterize the resulting spin oscillations. 
To estimate the critical coupling, we identify the transition from a regime characterized by Rabi-like zero-average oscillations to a self-trapped regime, where the magnetization oscillates around a negative value.
%Theory predicts this transition to occur at $\Omega = \Omega_c /2$, giving an estimate of $\Omega_c = 2\pi \times 800$ Hz. \\
Considering that theory predicts this transition to occur at $\Omega = \Omega_c /2$, we measure $\Omega_c = 2\pi \times 750(50)$ Hz .\\

\paragraph{Data acquisition and postselection protocol ---}
Spontaneous $\mathbb{Z}_2$ symmetry-breaking occurs only if $\delta_\mathrm{eff}\simeq0$.
In the experiment, we have a tunable external magnetic field $B$ and a finite atomic density $n$, which contribute to $\delta_\mathrm{eff}$. In particular, 
$\hbar\delta_\mathrm{eff}=\hbar(\omega_{\mu w}-\omega_\text{HF})+ (3/2)\mu_B B-n\Delta$, 
where $\omega_{\mu w}$ and $\omega_\text{HF}$ are the actual applied microwave frequency and the bare hyperfine transition frequency. In order to fulfill the spontaneous $\mathbb{Z}_2$ symmetry-breaking condition $\delta_\mathrm{eff}=0$, we tune the magnetic field $B$ while $\omega_{\mu w}$ is kept fixed.  

On a timescale of $\sim 10$ minutes,
the experiment is subject to fluctuations in the atom number ($\lesssim10\%$), inducing a variation of $n \Delta$ so that the magnetic field $B$ has to be changed accordingly. In practice, we monitor the magnetization averaged in space and over $\sim 10$ realizations,  $\overline{\langle Z(x)\rangle}$, and tune the magnetic field $B$ to keep $\overline{\langle Z(x)\rangle}$ close to zero, which is a good proxy for $\delta_\mathrm{eff}\simeq0$ due to $\mathbb{Z}_2$ symmetry.

Measuring the pre-ramp atom density $n^i$ via a non-destructive PCI and knowing both the external magnetic field $B^i$ and $\omega_{\mu w}$ allows us to estimate the per-shot effective detuning to postselect shots having $\vert\delta^i_\mathrm{eff}\vert$ below a set threshold.
In practice, the external magnetic field $B$ is known up to a residual value $B_\mathrm{res}$ which can vary on the order of $\SI{10}{\micro\gauss}$ on a timescale of a few hours.
Since that timescale is much longer than the typical dataset acquisition time, this residual field can be calibrated dataset by dataset and thus be taken into account in the estimation of the effective detuning.\\

\paragraph{GP simulations ---}
We simulate the magnetic domain formation with two coupled one-dimensional Gross--Pitaevskii equations for the two components of $^{23}$Na~\cite{Cominotti2023,Zenesini2024}, confined in a flat-bottom box potential of length $300~\mu$m. Inside the box, the density $n_0$ is uniform, apart from a layer of the order of the healing length next to the walls. Due to the interaction asymmetry $g_{11}\neq g_{22}$, we choose $\delta$ to compensate the corresponding mean-field shift at density $n_0$, so that the two ferromagnetic states are degenerate in the bulk. To seed the symmetry-breaking, mimicking the fluctuations present in the experiment, before the real-time evolution we add white noise to the density of each component. For each $\tau_q$, we repeat the same ramp many times, each time starting from an independent noise sample, and average the results over these realizations.

This 1D model relies on the assumption that the radial degrees of freedom are frozen. This assumption does not hold exactly in the elongated 3D condensate of the experiment harmonically trapped in the radial direction with a frequency of 2\,kHz, therefore the microscopic dynamics can differ from the simulated one. In the 3D system, since the critical Rabi frequency $\Omega_c=|\kappa|n/\hbar$ depends on the local density, the transition is not crossed simultaneously over the cross section. The detuning that compensates the interaction asymmetry $g_{11}\neq g_{22}$ is exact only at one density $n^\ast$, i.e. at a single radius; elsewhere a residual effective detuning, proportional to $(g_{22}-g_{11})(n-n^\ast)$, favours one of the two components. Moreover, in 3D the DW are surfaces spanning the radial cross section, which can bend and excite radial modes. This provides relaxation channels absent in 1D and changes how the walls coarsen and annihilate in the fast ramp regime. We therefore expect the 1D simulations to capture the scaling of the defect density with $\tau_q$, while non-universal quantities, such as the microscopic details of the dynamics after the fast ramps and the relaxation timescales, may differ from the experiment. 

\end{document}